\documentclass[11pt,a4paper]{article}
\ifdefined\XeTeXversion\else\usepackage[T1]{fontenc}\fi
\usepackage[margin=24mm,top=25mm,bottom=25mm,headheight=15pt]{geometry}
\usepackage{lmodern,amsmath,amssymb,graphicx,xcolor,fancyhdr}
\definecolor{ink}{HTML}{14364A}
\definecolor{accent}{HTML}{A63D1D}
\usepackage[colorlinks=true,urlcolor=accent,linkcolor=ink]{hyperref}
\newcommand{\paperTitle}[2]{\def\topic{#1}\hypersetup{pdftitle={#2},pdfauthor={Daniel Dutu}}%
{\sffamily\bfseries\color{ink}\fontsize{23}{26}\selectfont\raggedright #2\par}
{\sffamily Daniel Dutu\quad {\small\href{https://orcid.org/0009-0009-1348-3383}{ORCID 0009-0009-1348-3383}}\quad {\small Independent researcher, Bucharest, Romania}\par\small\href{mailto:danieldutu3.14@gmail.com}{danieldutu3.14@gmail.com}\hfill\href{\sourceurl}{Proof and verification files}}\par\medskip}
\newcommand{\disclosure}{\section*{Statements and declarations}
\textbf{Author contribution.} Daniel Dutu selected the literature and questions, developed ideas and arguments, checked proofs and interpreted results.\par\textbf{Funding.} This research received no external funding.\par\textbf{AI assistance.} This working paper was developed with substantial assistance from generative AI, including GPT-6.3 Astra, Muse Ember, DeepSeek Flash and Gemini. AI systems helped search the literature, proposed mathematical arguments, drafted proofs and manuscript text, wrote verification programs, and assisted in running checks and reviewing results. The computations test the stated finite claims. The manuscript has not undergone external peer review. The accompanying Lean formalization was developed with assistance from GPT-6.3 Astra. No priority claim is made. The \href{\sourceurl}{accompanying files} contain the source checks and instructions.\par\textbf{Data and code availability.} The preprint and reproducibility archive are available at \href{https://doi.org/10.5281/zenodo.25228493}{10.5281/zenodo.25228493}.\par\textbf{Reuse.} \href{https://creativecommons.org/licenses/by/4.0/}{CC BY 4.0} for the manuscript and data. The accompanying verification code uses the MIT license.}

\newcommand{\sourceurl}{https://github.com/danieldutu/conjectures/tree/3e5c12a09f0ac6982bcf7885b6bd7980502d2ca8/extensions/pinwheel/cap81}

\begin{document}

\paperTitle{01   PINWHEEL SCHEDULING}{The sharp deadline cap for seven pinwheel tasks}
\begin{abstract}
A pinwheel schedule assigns one task to each time slot so that every task occurs in every window of a prescribed length. For seven tasks with arbitrary positive integer deadlines we propose a sharp uniform clipping theorem. Replacing every deadline greater than 81 by 81 preserves feasibility, even if several deadlines change at once. For each integer cap between 72 and 80, all feasible instances that lose feasibility belong to a single family up to permutation. Their first six deadlines are 3, 5, 7, 7, 17 and 53, and the seventh is at least 81. A cyclic schedule of length 162 witnesses feasibility at the boundary. A separate computation with vectors of elapsed times rules out a seventh deadline of 80. For the upper bound we partition the sorted six-dimensional domain using explicit schedules and finite certificates bounding the number of spare slots. Together these certificates account for all 470,155,077 sorted six-tuples of clipped deadlines. They can be checked without repeating the search that produced them.
\end{abstract}
\par
\smallskip

Unrefereed computer-assisted proof. The data in \href{https://github.com/danieldutu/conjectures/blob/3e5c12a09f0ac6982bcf7885b6bd7980502d2ca8/extensions/pinwheel/cap81/direct81.json}{direct81.json}, \href{https://github.com/danieldutu/conjectures/blob/3e5c12a09f0ac6982bcf7885b6bd7980502d2ca8/extensions/pinwheel/cap81/extra78.json}{extra78.json} and \href{https://github.com/danieldutu/conjectures/blob/3e5c12a09f0ac6982bcf7885b6bd7980502d2ca8/extensions/pinwheel/cap81/words72.json}{words72.json} are checked by \href{https://github.com/danieldutu/conjectures/blob/3e5c12a09f0ac6982bcf7885b6bd7980502d2ca8/extensions/pinwheel/cap81/check.py}{check.py}. A separate \href{https://github.com/danieldutu/conjectures/blob/3e5c12a09f0ac6982bcf7885b6bd7980502d2ca8/extensions/pinwheel/cap81/lower.py}{implementation} verifies the rejection at 80.

The question comes from the pinwheel scheduling problem studied by \href{https://arxiv.org/pdf/2111.01784#page=3}{G\k{a}sieniec, Smith and Wild}. The sharp six-task example credited to \href{https://github.com/MathIsEvenEasier/pinwheel-kernel-counterexample}{MathIsEvenEasier} is prior work. It is background here: the argument below needs no smaller-cap theorem as an input. Two earlier notes in this series are also background, namely the \href{https://github.com/danieldutu/conjectures/blob/3e5c12a09f0ac6982bcf7885b6bd7980502d2ca8/extensions/pinwheel/cap36/README.md}{sharp six-task cap 36} and the \href{https://github.com/danieldutu/conjectures/blob/3e5c12a09f0ac6982bcf7885b6bd7980502d2ca8/extensions/pinwheel/seven.md}{seven-task result for the prefix $(3,4,5)$}.

\section*{Statement}

Each slot serves exactly one task. A task with deadline $d$ must occur in every block of $d$ consecutive slots. Idle slots, if allowed, can always be filled arbitrarily without harming any deadline, so we may assume every slot carries a task label. Deadlines are positive integers. Write them in nondecreasing order $d_1\le\cdots\le d_7$ and define clipping at $K$ by $\operatorname{clip}_K(d)_i=\min(d_i,K)$. Enlarging a deadline preserves every schedule, so a schedule for smaller deadlines also serves larger ones. The converse is the question: when does the tighter clipped instance remain feasible whenever the original is?

\textbf{Theorem.} Let $p_0=(3,5,7,7,17,53)$.

\begin{enumerate}
\item \textbf{Cap 81 works.} If a seven-task instance is feasible, so is its    clip at $81$. The cap $81$ is the least uniform cap with this    property.
\item \textbf{Unique exception at every cap from 72 to 80.} For each integer    $K$ with $72\le K\le 80$, a feasible instance fails to remain    feasible after clipping at $K$ if and only if, up to permutation,    it is $(p_0,g)$ for some integer $g\ge 81$.\end{enumerate}

Part 2 includes caps below $81$: the same single family is the only obstruction throughout the range. Clipping can change an instance only when its largest deadline exceeds $K$, and then the clipped instance still has largest deadline $K$.

The proof has three finite ingredients. Positive cyclic words cover $432{,}357{,}967$ of the $470{,}155{,}077$ possible clipped six-prefixes at cap $81$. Layered spare certificates exclude the remaining $37{,}797{,}110$. A separate frontier computation rejects the prefix $p_0$ at last deadline $80$, while a 162-slot word attains $81$. Literal words with maximum gap at most $72$ then transfer the classification to every cap from $72$ to $80$.

\section*{Words, gaps, and ages}

Label the tasks $A$ through $G$ in deadline order. In a cyclic word, the \emph{gap} of a letter is the maximum difference in service times of two consecutive occurrences, counting cyclically; equivalently it is one plus the longest run of slots missing that letter. Sort the seven gaps increasingly as $s_1\le\cdots\le s_7$.

\textbf{Lemma 1 (sorted gaps).} A cyclic word can be labelled to meet sorted deadlines $d_1\le\cdots\le d_7$ if and only if $s_i\le d_i$ for every $i$.

Indeed, a letter with gap $g$ lies in every block of $g$ consecutive slots and is absent from some block of $g-1$ slots, so it can only serve a deadline at least $g$. Labelling letters in increasing gap order against increasing deadlines therefore works whenever any labelling works. For necessity, if $s_i>d_i$ for some $i$, then at least $8-i$ letters have gap at least $s_i>d_i$, while at most $7-i$ deadlines are at least $s_i$, because $d_i<s_i$ and deadlines are sorted. Some such letter would miss its deadline.

A schedule need not be periodic for the negative arguments below. They rule out arbitrary schedules directly. The \emph{age} of a task is the number of slots since it last ran, with age $0$ just after a service. One slot increments every age by $1$ and resets the served task to $0$. A move is legal when every new age is strictly below its deadline. Leaving all ages at $0$ before the first slot enforces the first window for every task, which is the correct initial condition for schedules that must meet deadlines from the start.

\section*{Reduction at cap 81}

Sort the deadlines. If $d_7\le 81$, clipping at $81$ changes nothing. Otherwise write $p_i=\min(d_i,81)$ for $i\le 6$. The clipped instance is exactly $(p,81)$, where $p$ is a nondecreasing six-tuple with entries in $\{1,\dots,81\}$. There are $\binom{81+6-1}{6}=\binom{86}{6}=470{,}155{,}077$ such prefixes, counted with repetition. It suffices to classify every prefix $p$: either a word certifies $(p,81)$, or no feasible original can clip to $p$. The first six deadlines of an original with $p_i<81$ satisfy $d_i=p_i$; a larger original deadline can only hide inside the clipped value $81$.

\textbf{Positive certificates.} Each word in the certificate has all seven letters and maximum gap at most $81$. By Lemma 1 it certifies every clipped instance $(p,81)$ whose coordinates dominate its first six sorted gaps. Such a word also serves any original dominating $(p,81)$, in particular any original with clip prefix $p$ and last deadline at least $81$, however many of its deadlines exceed $81$.

\textbf{Negative certificates and the spare bound.} A negative certificate starts from $k\le 6$ sorted deadlines $q_1\le\cdots\le q_k$, each strictly below $81$. Keep only those $k$ clocks. Services of every other task are \emph{spares}: they increment all $k$ ages and reset nothing. The certificate is a list of layers $L_0,\dots,L_m$ of age vectors, with ages sorted inside each block of equal deadlines. Layer $L_0$ contains the zero vector. For every listed state, each legal service successor has a componentwise younger or equal representative in its own layer, each legal spare successor has such a representative in the next layer, and no legal spare successor exists from the last layer. The checker verifies these properties directly for all $379$ certificates, with $184{,}843$ states in $2{,}566$ layers.

\textbf{Lemma 2 (spare bound).} Any schedule of the $k$ retained tasks with deadlines $q$ contains at most $m$ spares. The same bound applies to any smaller deadlines, since ages legal for the smaller deadlines are legal for $q$.

Starting from zero ages, match each real clock to a representative clock of the same deadline, equally ranked inside each equal-deadline block. Inductively some listed state in layer $\ell$, where $\ell$ is the number of spares so far, is componentwise at most the real sorted ages. A real service is simulated by serving the matched representative clock: increment and reset preserve the inequalities, and re-sorting inside blocks preserves them by monotonicity of order statistics, so legality is preserved. A real spare increments all clocks and moves to a younger or equal representative in layer $\ell+1$. The last layer admits no legal spare, and neither does any real state with componentwise greater or equal ages. Hence at most $m$ spares can occur.

Apply Lemma 2 with spares equal to services of the dropped tasks. Pad $q$ on the right with $81$s to length six, \emph{after} dropping the clocks; padding is used only to compare prefixes. If $p$ is componentwise at most the padded vector, then for each retained index $i\le k$ we have $p_i\le q_i<81$, so $d_i=p_i\le q_i$. A feasible original would give a schedule of the retained tasks with infinitely many spares, because the dropped task with largest deadline still has a finite deadline and recurs forever. Lemma 2 forbids this. Several original deadlines may exceed $81$; all but the retained $k$ are dropped together, and one finite dropped deadline already forces infinitely many spares.

\section*{Coverage of all prefixes}

The checker scans prefixes by branching on the next entry. At a node with $k$ entries chosen and last entry $a$, it keeps bitsets of the words fitting the chosen coordinates and of the negatives dominating them. A subtree has $\binom{81-a+6-k}{6-k}$ completions, the number of multisets of the remaining length over $\{a,\dots,81\}$. If some fitting word has sixth sorted gap at most $a$, it fits every completion by sortedness, and the whole subtree is positive. If no word fits and a surviving negative has value $81$ at position $k+1$ (or $k=6$ with any surviving negative), every completion is at most the padded negative, every completion is impossible, and the whole subtree is negative. Otherwise the scan branches on the next entry from $a$ through $81$. No padded negative dominates a word's first six sorted gaps, so positive and negative boxes are disjoint. The verified counts are $432{,}357{,}967$ positive, $37{,}797{,}110$ negative, and $0$ missing, exhausting the domain.

Now take any feasible original with $d_7\ge81$ and clip prefix $p$. The prefix cannot lie in a negative box, by Lemma 2. It therefore lies in a positive box, and its word serves $(p,81)$, which is the clip at $81$. This proves sufficiency of cap $81$, simultaneously for all coordinates above the cap. Necessity and the finer classification occupy the next two sections.

\section*{Sharpness: one word, one rejection}

The cyclic word (concatenate the three lines)

\begin{verbatim}
CABDACBAEDABCADBACEABDACBAFDABCADBAECABDACBADEABCADBAC
FABDACBAEDABCADBACEABDACBAGDABCADBAECABDACBADEABCADBAF
CABDACBAEDABCADBACEABDACBADFABCADBAECABDACBADEABCADBAG
\end{verbatim}

has length $162$ and sorted cyclic gaps $(3,5,7,7,17,53,81)$. By Lemma 1 it serves $(p_0,81)$, hence every $(p_0,g)$ with $g\ge 81$. Equivalently, with letters assigned deadlines $(3,5,7,7,17,53,81)$ in order, every window of each deadline length contains its letter, and some window of one fewer slot misses it, for all seven letters.

\textbf{Proposition (rejection at 80).} No schedule meets $(3,5,7,7,17,53,80)$.

Suppose a schedule exists. Start just after a service of the seventh task, late enough that every task has appeared. The seventh age is $0$ and the other six ages are at least $1$. Relax the other six ages to $1$. A younger start preserves every continuation: applying the same services keeps each relaxed age at most the corresponding real age, by induction, since incrementing and resetting to $0$ are monotone. It therefore suffices to show that the relaxed start has no infinite legal continuation.

Track reachable states step by step, grouped by the first five ages $(A,B,C,D,E)$ with deadlines $(3,5,7,7,17)$. In each group keep the Pareto-minimal pairs of the last two ages $(F,G)$, with deadlines $53$ and $80$. Sorting pairs by the $F$ age and retaining strict record lows of the $G$ age gives exactly this minimal antichain. The relaxed start is the single state with key $(1,1,1,1,1)$ and pair $(1,0)$. After one step the frontier is:

\begin{center}\small\setlength{\tabcolsep}{4pt}\begin{tabular}{ll}\hline
first five ages & retained $(F,G)$ pairs\\
\hline
Each permutation of $(0,2,2,2,2)$ & $(2,1)$ in each group\\
$(2,2,2,2,2)$ & $(0,1)$, $(2,0)$\\\hline\end{tabular}\end{center}

The last row has the two one-step choices that serve $F$ or $G$.

The update is exact. Serving one of the first five increments both last ages of every retained pair. Serving $F$ resets the $F$ age to $0$, so only the smallest old $G$ age in the group can matter; serving $G$ symmetrically only needs the smallest old $F$ age. An idle slot needs no branch: replacing it by a service of $F$ leaves every other age unchanged and makes the $F$ age younger, so any continuation after an idle slot is also legal after serving $F$. Pruning within a group discards only pairs dominated by a retained pair with the same first five ages.

The invariant is that after each step, for every state reachable from the relaxed start there is a retained state componentwise at most that state. Its ages are younger or equal in all seven coordinates, possibly under a different first-five key. It holds at the start. Given a real successor by one service, serve the same task from a retained younger state. The successor is generated before pruning, with the extremal choices above only improving the last two ages, and pruning replaces it by a retained state no older in any coordinate. Legality is preserved throughout because younger ages stay below the same deadlines. Consequently an infinite real schedule would force a nonempty retained frontier at every step.

Both computations reach an empty frontier after $255$ steps. Emptiness contradicts the invariant, so no schedule meets $(p_0,80)$. By monotonicity no cap below $81$ can work for all instances: the feasible instance $(p_0,81)$ clips at any $K\le 80$ to an instance componentwise at most $(p_0,80)$, which is infeasible. Together with sufficiency, $81$ is the least uniform cap.

\section*{Worked example: the exceptional prefix and its neighbour}

The sharp word above is the whole story at $p_0$: feasible with last deadline $81$, infeasible with $80$, and therefore infeasible after clipping at every $K\le 80$. Its immediate neighbour with sixth deadline $54$ behaves oppositely. The 54-slot word

\begin{verbatim}
CABDACBAEDABCADBACEABDACBAFDABCADBAECABDACBADEABCADBAG
\end{verbatim}

has sorted gaps $(3,5,7,7,17,54,54)$. Raising the sixth deadline from $53$ to $54$ drops the required seventh gap from $81$ to $54$, so this neighbour is feasible after clipping at every $K\ge 54$, including all $K$ from $72$ to $80$. The transfer proof below shows that this pattern is general: every feasible prefix except $p_0$ itself has such a witness with maximum gap at most $72$.

\section*{Transfer to caps 72 through 80}

Fix $K$ with $72\le K\le 80$. Words with maximum gap at most $72$ also have maximum gap at most $K$, so one literal check at $72$ serves the whole range; the checker nevertheless tests every $K$ directly. The certificate pools $497$ words: the $407$ base words, $14$ further words, $39$ more words, and $37$ words added expressly for cap $72$. Exactly $410$ pooled words have maximum gap at most $72$, rising to $483$ at cap $80$.

Call the first six sorted gaps of a base word a \emph{generator}. There are $407$ generators with multiplicity. The finite transfer claim, verified from literal gaps, is:

Among the generators together with the six sorted unit increments of $p_0$, every prefix except $p_0$ itself dominates the first six sorted gaps of some pooled word with maximum gap at most $72$. Equivalently, the set of such prefixes dominating no retained six-gap vector at any $K$ from $72$ to $80$ is exactly $\{p_0\}$.

The six increments sort to five distinct vectors, since $p_0$ has a repeated entry $7$: $(4,5,7,7,17,53)$, $(3,6,7,7,17,53)$, $(3,5,7,8,17,53)$, $(3,5,7,7,18,53)$, and $(3,5,7,7,17,54)$. The last is the worked neighbour above.

Now let $d$ be feasible with $d_7>K$, so clipping at $K$ changes $d$. Let $p_i=\min(d_i,81)$ for $i\le 6$ and $q$ be a generator with $q\le p$, supplied by the positive coverage at cap $81$. To apply that coverage when $d_7<81$, first enlarge the last deadline to $81$. This preserves feasibility and leaves $p$ unchanged. If $q\ne p_0$, choose a pooled word $u$ with maximum gap at most $72\le K$ and first six gaps at most $q$. Sortedness gives $u_i\le u_7\le K$ for $i\le 6$, and $u_i\le q_i\le p_i\le d_i$, so $u$ meets $\operatorname{clip}_K(d)$ in every coordinate. Clipping at $K$ therefore preserves feasibility. This covers every case in which some early deadline exceeds $K$, and the case $K<d_7<81$ as well, because the same word $u$ already serves $d$ itself. The case $q\ne p_0$ cannot arise when $p=p_0$: then $u$ would serve $(p_0,K)$, contradicting the rejection.

It remains to consider $q=p_0\le p$. If $p\ne p_0$, let $i$ be the first index with $p_i>p_{0,i}$. Incrementing coordinate $i$ of $p_0$ gives a vector componentwise at most $p$ before sorting, since $p_{0,i}+1\le p_i$ and every other coordinate is unchanged and at most $p$; sorting both sides preserves the inequality by order statistics, so the sorted increment is at most $p$. That increment is covered at cap $72$ by the finite claim, and the argument above applies. Hence $p=p_0$. Every entry of $p_0$ is below $81$, so $p_i=\min(d_i,81)=p_{0,i}$ forces $d_i=p_{0,i}$ for $i\le 6$. If $d_7\le 80$ then $d$ is componentwise at most $(p_0,80)$ in its first six coordinates and equals it or is tighter in the last, contradicting the rejection. Thus $d_7\ge 81$, which is the exceptional family. Its clip at $K$ is $(p_0,K)$, infeasible by the rejection and monotonicity. Conversely every $(p_0,g)$ with $g\ge 81$ is feasible by the sharp word and fails under every clip $K\le 80$. This proves part 2 of the theorem. Instances with $d_7\le K$ are unchanged by clipping and need no argument.

\textbf{Remark on $71$.} The range stops at $72$ in this note. The earlier $(3,4,5)$ note cited above records a different feasible instance whose clip fails at $71$, so uniqueness cannot extend to $71$. That dependency is prior work and is not rechecked here; the exception classification above makes no claim for caps below $72$.

\section*{Verification}

From the linked \texttt{cap81} directory, with Python $3.9$ or later and assertions enabled:

\begin{verbatim}
python3 -B check.py
python3 -B lower.py
\end{verbatim}

Both scripts use the Python standard library and require assertions. The main checker authenticates the three JSON inputs by SHA-256, computes cyclic gaps, checks all negative layers, counts all prefixes, tests the generator and increment sets together at every cap from 72 to 80, and rejects the seventh deadline 80. The second program reads no certificate and implements the lower-bound search independently.

\textbf{Formal verification.} The \href{\sourceurl/lean}{Lean 4 companion} proves both statements for arbitrary task order. Its schedule definition uses all nonnegative time slots and does not assume periodicity. The theorems \texttt{Pinwheel.universal} and \texttt{Pinwheel.unique\_family} use four finite checks via \texttt{native\_decide}, so verification also relies on the Lean compiler and runtime. To replay the proof with Lean 4.24.0 on the path, run \texttt{python3 -B verify.py} from the \texttt{cap81/lean} directory.

\section*{Credits and scope}

The kernel question and state-graph viewpoint are due to \href{https://arxiv.org/pdf/2111.01784#page=3}{G\k{a}sieniec, Smith and Wild}; the sharp six-task obstruction is credited to \href{https://github.com/MathIsEvenEasier/pinwheel-kernel-counterexample}{MathIsEvenEasier}. The \href{https://github.com/danieldutu/conjectures/blob/3e5c12a09f0ac6982bcf7885b6bd7980502d2ca8/extensions/pinwheel/cap36/README.md}{six-task cap 36} and the \href{https://github.com/danieldutu/conjectures/blob/3e5c12a09f0ac6982bcf7885b6bd7980502d2ca8/extensions/pinwheel/seven.md}{$(3,4,5)$ seven-task note} are earlier results in this series and are cited as background only. This note is an unrefereed computer-assisted proof: the theorem is exactly as strong as the literal words, the layer certificates, and the frontier computation checked by the accompanying scripts. No bound on the shortest period of an arbitrary feasible instance is claimed beyond the words exhibited, and no priority claim is made.

\disclosure

\section*{References}
\begin{enumerate}
\item G\k{a}sieniec, L., Smith, B., Wild, S. (2021). Towards the 5/6-Density Conjecture of Pinwheel Scheduling. \url{https://arxiv.org/abs/2111.01784}
\item MathIsEvenEasier. Six-task counterexample to the pinwheel kernel conjecture. \url{https://github.com/MathIsEvenEasier/pinwheel-kernel-counterexample}
\end{enumerate}
\end{document}